\documentclass[twoside,leqno,twocolumn]{article}

\usepackage[letterpaper]{geometry}

\usepackage{siamproceedings}

\usepackage[T1]{fontenc}
\usepackage{amsfonts}
\usepackage{graphicx}
\usepackage{epstopdf}
\usepackage{enumitem}
\usepackage{algorithmic}
\ifpdf
\DeclareGraphicsExtensions{.eps,.pdf,.png,.jpg}
\else
\DeclareGraphicsExtensions{.eps}
\fi

\newsiamremark{remark}{Remark}
\newsiamremark{hypothesis}{Hypothesis}
\crefname{hypothesis}{Hypothesis}{Hypotheses}
\newsiamthm{claim}{Claim}

\usepackage{amsopn}

\def\MdR{\ensuremath{\mathbb{R}}}

\newtheorem{pruningrule}{Reduction Rule}

\newtheorem{splitcertificate}{Split Certificate}

\usepackage{numprint} %
\usepackage{booktabs}
\usepackage{multirow}
\usepackage{array}
\usepackage{colortbl}
\usepackage{longtable}
\usepackage[usenames,dvipsnames]{xcolor}
\usepackage{tcolorbox} 
\definecolor{shade1}{gray}{0.95} %
\definecolor{shade2}{gray}{0.99} %
\usepackage{placeins}
\usepackage{tikz}
\usepackage[labelformat=simple]{subcaption}

\usepackage{amssymb}
\usepackage{subcaption}
\usepackage{algorithmic}

\usepackage{bm}
\usepackage{siunitx}

\begin{document}
	
	\newcommand\relatedversion{}
	\renewcommand\relatedversion{\thanks{Source code: \protect\url{https://github.com/KaHIP/HeiCut}}}
	
	\title{\Large HyperCactus: Finding All Minimum Cuts in Hypergraphs\relatedversion}
	
	\author{
		Adil Chhabra\thanks{Heidelberg University, Germany
			(\email{adil.chhabra@informatik.uni-heidelberg.de},
			\email{christian.schulz@informatik.uni-heidelberg.de},
			\email{loris.wilwert@larilo.lu}).}
		\and Christian Schulz\footnotemark[2]
		\and Bora U\c{c}ar\thanks{CNRS and LIP (UMR 5668 CNRS - ENS Lyon - UCB Lyon 1 - Inria), France
			(\email{bora.ucar@ens-lyon.fr}).}
		\and Loris Wilwert\footnotemark[2]
	}
	
	\date{}
	
	\maketitle

	\fancyfoot[R]{}

	\pagenumbering{arabic}
	\fancyfoot[C]{\thepage}
	
	\begin{abstract} A minimum cut of a hypergraph is a partition of its vertices into two non-empty sets that minimizes the total weight of hyperedges containing vertices in both sets. Since multiple distinct partitions may attain the same minimum value, finding all minimum cuts requires recovering the complete set of such partitions.
		This problem has applications across network reliability, VLSI design, and community detection. We present the first practical and scalable algorithm for computing all minimum cuts of a hypergraph through a hypercactus representation, building on and optimizing the theoretical framework of Chekuri and Xu.
		To make this framework effective in practice, we apply exact data reductions that preserve the full family of minimum cuts in the input, and optimize the hypercactus construction through improved handling of contractions and an efficient implementation of the core recursion step.
		Our experiments on 488 real-world hypergraphs with up to 13 million vertices show that our algorithm is effective at solving both weighted and unweighted \hbox{instances at scale.} On instances with positive minimum cut values, our algorithm solves 100\% of weighted and 89.8\% of unweighted instances within the given time limit, compared to 47.9\% and 47.0\%, respectively, for the baseline implementation.
	\end{abstract}
	
	\section{Introduction.}
	
	Many systems of practical interest involve interactions among more than two entities at a time. Examples arise in communication networks, database systems, circuit design, and computational biology.  Hypergraphs provide a natural model for such higher-order structure: unlike graphs, whose edges encode only pairwise relationships, hypergraphs use hyperedges that may connect arbitrary subsets of vertices~\cite{doi:10.1126/science.aad9029}. This makes them a suitable representation for multiway dependencies and group-level interactions.
	
	The minimum cut of a hypergraph is a partition of the vertices of a hypergraph into two non-empty sets such that the total weight of the edges crossing the partition is minimized. In this work, we study the problem of finding \emph{all global minimum cuts} of a hypergraph. Our goal is to compactly represent every minimum cut of the input hypergraph.
	This stronger objective is important because a hypergraph may have several cuts of minimum value, and thus restricting attention to one optimum cut may obscure structurally different ways in which the instance can fail, decompose, or be separated. In applications, these alternatives can be just as important as the optimum value itself. For example, in network reliability, different minimum cuts describe different weakest points of the system. In VLSI design, they reveal multiple equally sparse separations of tightly interacting components that can be used to minimize interconnections between microprocessor blocks and thus reduce costs. 
	In clustering and community detection, having access to all minimum cuts allows one to select cuts based on additional criteria, such as balance, rather than accepting a potentially trivial minimum cut~\cite{DBLP:conf/esa/HenzingerN0S20}.
	Finding all minimum cuts is also an important subproblem for edge-connectivity augmentation algorithms~\cite{Gabow1991, Naor1997}, where increasing the minimum cut value requires addressing all existing minimum cuts rather than just a single one. Broadly, a scalable solver for finding all minimum cuts of a hypergraph can support applications that rely on graph-based solvers, such as those in network reliability~\cite{kargernetworkreliability,Ramanathannetworkreliability}, VLSI design~\cite{KrishnamurthyVLSI}, clustering~\cite{HARTUV2000175,wucutclustering1993}, community detection~\cite{cai2005community}, \hbox{and combinatorial optimization~\cite{padbergtsp}.}
	
	An effective way to encode all minimum cuts compactly is through a \emph{hypercactus}. 
	A hypercactus is a compact representation of size linear in $|V|$, where $V$ is the vertex set of the hypergraph, that preserves all minimum cuts of the original hypergraph. 
	Thus, instead of viewing the solution as an exponentially large family of subsets of $V$, one can work with a succinct object that captures the complete minimum cut structure. 
	While scalable solvers exist to compute graph minimum cuts and cactus representations, there exists no implemented and experimentally validated algorithm for constructing a hypercactus in the hypergraph setting. Chekuri and Xu~\cite{chekurihypergraphmincut} provide a theoretical framework for constructing \emph{hypercacti}, with asymptotic running time matching that of computing a single minimum cut. This leaves a clear gap between theory and practice. 
	
	This paper makes the following key contributions:
	\begin{itemize}
		\item We present the first practical, scalable implementation of the theoretical hypercactus framework. We combine exact data reductions that shrink the input while preserving all minimum cuts with several optimizations of the main recursive construction step.
		
		\item We prove the correctness of our algorithmic optimizations; the exact reduction phase preserves all minimum cuts, while four novel constant-time \emph{split certificates} enable us to replace explicit minimum cut enumeration with an efficient existence test, either resolving the query directly or simplifying the remaining search.
		
		\item We provide extensive experimental analysis on 488 real-world hypergraphs with up to 13 million vertices, demonstrating the scalability of our algorithm, which solves 100\% of weighted and 89.8\% of unweighted instances with positive minimum cut values within the given resource limits, compared to 47.9\% and 47.0\%, respectively, for the baseline.
	\end{itemize}
	
	\section{Preliminaries.}
	\label{sec:prelim}
	
	\subsection{Basic Concepts.}
	\subparagraph*{Hypergraph.}
	An \emph{undirected hypergraph} $H=(V,E)$ consists of a vertex set $V$ and a multiset of hyperedges $E$, where each hyperedge $e \in E$ is a subset of $V$. 
	The vertices contained in $e$ are called its \emph{pins}. 
	We write $n := |V|$ for the number of vertices, $m := |E|$ for the number of hyperedges, and
	$p := \sum_{e \in E} |e|$
	for the total number of pins. 
	We consider weighted hypergraphs with vertex-weight function $c:V \rightarrow \MdR_{\ge 0}$ and hyperedge-weight function $\omega:E \rightarrow \MdR_{\ge 0}$. 
	Both extend to sets by summation.
	
	A hyperedge $e$ is \emph{incident} to a vertex $v$ if $v \in e$. 
	For a vertex $v \in V$, let $I(v) := \{e \in E : v \in e\}$
	denote its incident hyperedges, and let $d_\omega(v) := \omega(I(v))$ be its weighted degree. 
	We write $\delta_\omega := \min_{v \in V} d_\omega(v)$ for the minimum weighted degree.
	
	\subparagraph*{Hypergraph Minimum Cut.}
	A cut of $H=(V,E)$ is a partition $(A,V \setminus A)$ with $\emptyset \neq A \subsetneq V$. Since either side uniquely determines the other, we sometimes represent the cut simply by one side, e.g., by $A$.
	Its value is the total weight of the hyperedges crossing the partition:
	\[
	\omega(A,V \setminus A) :=
	\sum_{e \in E \atop e \cap A \neq \emptyset,\; e \cap (V \setminus A) \neq \emptyset} \omega(e).
	\]
	The \emph{minimum cut value} of $H$ is
	$\lambda(H) := \min_{\emptyset \neq A \subsetneq V} \omega(A,V \setminus A).$
	A cut of value $\lambda(H)$ is a \emph{minimum cut}. 
	A cut is \emph{trivial} if it is of the form $(\{v\}, V \setminus \{v\})$ for some $v \in V$.
	In the absence of singleton hyperedges, a minimum trivial cut is obtained by isolating a vertex $v$ with minimum weighted degree, i.e., $d_\omega(v)=\delta_\omega$.
	A \emph{split} is a non-trivial minimum cut.
	For distinct vertices $s,t \in V$, an \emph{$s$--$t$ split} is a split that separates $s$ and $t$.
	
	\subparagraph*{Decompositions.}
	A \emph{contraction} of a vertex set $U \subseteq V$ replaces all vertices of $U$ by a single \emph{marker vertex} $x_U$. 
	The new vertex inherits the total weight $c(U)$, and every occurrence of a vertex of $U$ in a hyperedge is replaced by $x_U$. 
	Singleton hyperedges are removed, and parallel hyperedges are merged by summing their weights.
	
	Let $(V_1,V_2)$ be a split of a hypergraph $H$. 
	Then $\{H_1,H_2\}$ is a \emph{simple refinement} of $H$ if $H_1$ and $H_2$ are hypergraphs obtained through the split $(V_1,V_2)$ of $H$ and a new \emph{marker vertex} $x$ as follows:
	\begin{enumerate}
		\item $H_1$ is $H \setminus V_2$, such that $V_2$ gets contracted to $x$.
		\item $H_2$ is $H \setminus V_1$, such that $V_1$ gets contracted to $x$.
	\end{enumerate}
	If $\{H_1,H_2\}$ is a simple refinement of $H$, then the minimum cut values of $H_1$, $H_2$, and $H$ are all equal~\cite{chekurihypergraphmincut}.
	A set of hypergraphs $D = \{H_1,H_2,\dots,H_k\}$
	is a \emph{decomposition} of a hypergraph $H$ if it is obtained from $\{H\}$ by a sequence of operations, each of which replaces one hypergraph in the current set by a simple refinement. Each hypergraph $H_i \in D$ is called an \emph{element} of the decomposition.
	A hypergraph is \emph{prime} if it admits no split, that is, if all of its minimum cuts are trivial. 
	A decomposition is \emph{prime} if all hypergraphs in it are prime. 
	A \emph{solid polygon} is a hypergraph consisting of a hyperedge containing all of its vertices and, possibly, a cycle of 2-vertex edges, all having the same weight. The cycle-edge weight may be zero.
	A decomposition is \emph{standard} if each of its elements is either prime or a \hbox{solid polygon.}
	
	Every hypergraph has a unique minimal standard decomposition under refinement, called the \emph{canonical decomposition}~\cite{Cheng1999,cunningham1983decomposition}. 
	It is minimal in the sense that every standard decomposition is a refinement of the canonical decomposition. 
	The canonical decomposition captures the complete minimum cut structure of the hypergraph: if $D^c_H$
	is the canonical decomposition of $H$, then each minimum cut of $H$ corresponds to a minimum cut in a unique element $H_i \in D^c_H$, and each minimum cut of $H_i$ lifts back to a minimum cut of $H$~\cite{Cheng1999,cunningham1983decomposition}.
	
	\begin{figure*}[t]
		\centering
		\includegraphics[width=0.8\linewidth]{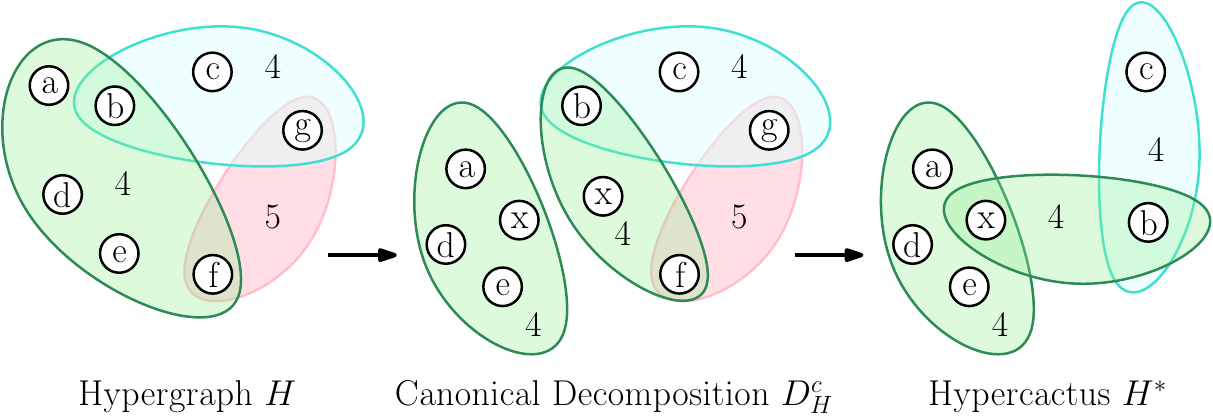}
		\caption{The canonical decomposition $D_H^c$ and the associated hypercactus $H^*$ of a hypergraph $H$. The canonical decomposition is obtained by contracting the split $(V_1 = \{a,d,e\}, V_2 = \{b,c,f,g\})$. For $H^*$, the elements of $D_H^c$ are first transformed and then connected via the marker vertex $x$. The vertex mapping is the identity, except for $\phi_{H^*}(f) = \phi_{H^*}(g) = b$.}
		\label{fig:hypercactus}
	\end{figure*}
	
	\subparagraph*{Hypercactus Representation.} 
	A \emph{hypercactus representation} of a hypergraph $H=(V,E)$ is a compact representation of size $O(n)$ that preserves all minimum cuts of $H$. 
	It consists of a hypercactus $H^*=(V^*,E^*)$ together with a vertex map $\phi_{H^*}:V \rightarrow V^*$ such that the minimum cuts of $H$ are exactly the sets $\phi_{H^*}^{-1}(S^*)$, where $S^*\subset V^*$ is a minimum cut of $H^*$.
	Here, $\phi_{H^*}^{-1}(S^*) := \{v \in V : \phi_{H^*}(v) \in S^*\}$ denotes the set of original vertices mapped to vertices in $S^*$.
	Structurally, a hypercactus is composed of \emph{blocks} and \emph{articulation vertices}. An articulation vertex is a vertex whose removal disconnects the hypercactus into at least two components, and a block is an inclusion-wise maximal vertex-induced subhypergraph containing no articulation vertex~\cite{chekurihypergraphmincut}. Each block is either a single hyperedge or a graph cycle consisting of 2-vertex edges.
	
	Intuitively, the two block types encode minimum cuts differently. In a cycle block, a minimum cut separates the cycle into two parts and therefore crosses exactly two cycle edges. In a hyperedge block, every non-trivial bipartition of the vertices incident to the hyperedge crosses that hyperedge, so a single hyperedge can encode many distinct minimum cut bipartitions.
	
	Every hypergraph admits such a hypercactus representation, which can be obtained from its canonical decomposition~\cite{chekurihypergraphmincut,Cheng1999}, as shown in Figure~\ref{fig:hypercactus}.
	
	\subparagraph*{Flows.}
	A \emph{flow network} is a directed graph $G=(V,E)$ with source $s \in V$, sink $t \in V$, and nonnegative capacity function $cap:E \rightarrow \MdR_{\ge 0}$. 
	An \emph{$s$--$t$ flow} is a feasible flow satisfying the capacity constraints and flow conservation at every vertex other than $s$ and $t$. 
	Its value is denoted by $|f|$, and it is \emph{maximum} if no other $s$--$t$ flow has larger value. Given an $s$--$t$ flow $f$, the residual graph $G_f$ is the directed graph on the same vertex set whose edges are exactly those arcs with positive residual capacity. In particular, an arc $(u,v)$ has residual capacity
	\[
	\operatorname{cap}_f(u,v)
	=
	\operatorname{cap}(u,v)-f(u,v)+f(v,u),
	\]
	and $(u,v)\in E(G_f)$ if and only if $\operatorname{cap}_f(u,v)>0$.
	By the Max-Flow Min-Cut Theorem~\cite{ford_fulkerson_1956}, the value of a maximum $s$--$t$ flow equals the value of a \hbox{minimum $s$--$t$ cut.}
	
	\subparagraph*{Lawler Expansion.}
	The \emph{Lawler expansion}~\cite{lawler1973cutsets} of a hypergraph $H=(V,E)$ is the directed graph
	$\vec{G}_H = (\vec{V},\vec{E})$ defined as follows. 
	For each hyperedge $e \in E$, introduce two auxiliary vertices $e^-$ and $e^+$. 
	Then $\vec{V} = V \cup E^- \cup E^+,$
	where $E^-=\{e^- : e \in E\}$ and $E^+=\{e^+ : e \in E\}$.
	For every hyperedge $e \in E$ and every pin $v \in e$, add the edges $(v,e^-), (e^+,v)$ with infinite capacity, and add the edge $ (e^-,e^+)$ with capacity $\omega(e)$.
	The Lawler expansion preserves $s$--$t$ cut values: every finite-capacity minimum $s$--$t$ cut in $\vec{G}_H$ corresponds to a minimum $s$--$t$ cut in $H$, and vice versa~\cite{lawler1973cutsets}. 
	Hence minimum $s$--$t$ cuts in a hypergraph can be computed via maximum flows in its Lawler expansion.
	A vertex of $\vec{G}_H$ is \emph{original} if it belongs to $V$. 
	For any set $C \subseteq \vec{V}$, let $o(C) := C \cap V$
	denote the original vertices \hbox{contained in $C$.}
	
	\subparagraph*{Tight Ordering.}
Let $v_1,\dots,v_n$ be an ordering of the vertices of a hypergraph $H$, and let
$V_i := \{v_1,\dots,v_i\}$
denote the prefix induced by the first $i$ vertices. 
For a vertex $v \notin V_{i-1}$, its \emph{containment contribution} with respect to $V_{i-1}$ is
$d'_\omega(v,V_{i-1})$
which is defined as the total weight of hyperedges that become fully contained in $V_{i-1} \cup \{v\}$ when $v$ is added. An ordering $v_1,\dots,v_n$ is a \emph{tight ordering} if $d'_\omega(v_i,V_{i-1}) \ge d'_\omega(v_j,V_{i-1})$
for all $1 \le i < j \le n$.
That is, at each step the next vertex is chosen to maximize its containment contribution to the current prefix. 
If $v_1,\dots,v_n$ is a tight ordering, $\{v_n\}$ is a minimum $v_{n-1}$--$v_n$ cut. A tight ordering is computed in $O(p + n \log n)$ time for weighted and $O(p)$ time for unweighted hypergraphs~\cite{makwongmincut2000}.

\subsection{Related Work.}

The minimum cut problem has been studied extensively in graphs, where several efficient exact and randomized algorithms are known~\cite{haomincut1992,henzingerflowedgecon2020,kargermincut1996,nagamochiedgecon1992,stoerwagner1997}. Classical approaches reduce the problem to computing $(n-1)$ minimum $s$--$t$ cuts via maximum flow. 
A greedy alternative by Nagamochi and Ibaraki~\cite{nagamochiedgecon1992} showed that a maximum adjacency (MA) ordering identifies a pair of vertices defining a minimum $s$--$t$ cut, thereby avoiding explicit flow computations. 
This line of work underlies a number of fast exact algorithms, while Karger's randomized contraction framework and later refinements via sparsification and tree packings led to efficient randomized methods~\cite{karger2000mincut,kargermincut1996}.
Gawrychowski~et~al.~\cite{gawrychowski2020mincut} improved Karger's tree-packing-based approach, achieving a randomized running time of $O(m \log^2 n)$.
Henzinger~et~al.~\cite{henzinger2024mincut} subsequently presented the first deterministic near-linear-time minimum cut algorithm for weighted graphs.
For practical minimum cut computation, Henzinger~et~al.~\cite{viecut} developed \textsc{VieCut}, a shared-memory parallel minimum cut solver that achieves substantial speedups through exact data reductions.

The problem of representing \emph{all} minimum cuts of a graph has also been studied extensively. Dinitz~et~al.~\cite{dinitz1976structure} gave the first polynomial-time algorithm for constructing a cactus representation that preserves all minimum cuts. Picard and Queyranne~\cite{Picard1980} showed that all minimum cuts separating two specified vertices can be recovered from a maximum flow, leading to flow-based cactus constructions analogous to the Gomory--Hu framework~\cite{Gomory1961}. Nagamochi and Kameda~\cite{Nagamochi1994CanonicalCR} introduced an $(s,t)$-cactus representation, and Nagamochi et al.~\cite{Nagamochi2012} derived an algorithm for computing the full minimum cut cactus. Karger and Stein~\cite{kargermincut1996} show that randomized contraction can be used to recover all minimum cuts and the associated cactus representation. More recently, Henzinger et al.~\cite{DBLP:conf/esa/HenzingerN0S20} proposed a fast practical algorithm for constructing cactus representations in graphs.

Finding minimum cuts in hypergraphs is considerably more challenging. 
A direct reduction to flows in a bipartite or directed representation is possible, but often impractical because it enlarges the instance and obscures the hypergraph structure. 
A more natural approach follows Queyranne’s observation that vertex orderings extend from graphs to arbitrary symmetric submodular functions~\cite{Queyranne1998}, and hence to hypergraph cut functions. 
This led to deterministic ordering-based algorithms for computing minimum cuts in hypergraphs, including those by Klimmek and Wagner~\cite{Klimmek1996} and Mak and Wong~\cite{makwongmincut2000}. 
These methods require $O(np + n^2 \log n)$ time on weighted and $O(np)$ time on unweighted instances. 
Chekuri and Xu~\cite{chekurihypergraphmincut} later introduced a sparsification framework based on $k$-trimmed certificates, yielding an $O(p + \lambda n^2)$ algorithm for unweighted hypergraphs. \textsc{HeiCut}~\cite{ChhabraHeiCut}, the current state-of-the-art for exact minimum cut computation on both weighted and unweighted hypergraphs, combines exact data reductions with the deterministic ordering-based solvers.
While its worst-case running time thus matches the ordering-based algorithms, in practice it is much faster due to highly effective \hbox{reduction rules.}

In contrast, the problem of finding \emph{all} minimum cuts in hypergraphs remains largely theoretical. 
Cheng~\cite{Cheng1999} shows that every hypergraph has a \emph{hypercactus} representation preserving all minimum cuts, since it can be derived from the canonical decomposition of the hypergraph, whose existence and uniqueness have been proven by Cunningham~\cite{cunningham1983decomposition}. 
Based on these results, Chekuri and Xu~\cite{chekurihypergraphmincut} describe a theoretical algorithm for constructing a hypercactus, whose time complexity is equivalent to that of computing a single minimum cut. 
He et al.~\cite{hecactus2024} propose a randomized Monte Carlo algorithm that returns a hypercactus with high probability, and subsequent work derandomized the approach in the graph setting~\cite{he_derand_2024}. 
Despite these advances, there is currently no practical, scalable implementation for constructing hypercactus representations of \hbox{large hypergraphs.}

\section{Computing All Minimum Cuts via Hypercactus.}
\label{sec:hypercactus}

In this section, we describe our algorithm for computing all minimum cuts of a hypergraph through a hypercactus representation.
We build on the theoretical framework of Chekuri and Xu~\cite{chekurihypergraphmincut} and introduce two main algorithmic improvements, detailed in the remainder of this section.
First, we adapt the exact data reduction rules of \textsc{HeiCut}~\cite{ChhabraHeiCut} to condense the input hypergraph while preserving all minimum cuts rather than only the minimum cut value.
Second, we optimize the prime decomposition procedure of Chekuri and Xu, reducing the work required to identify splits and handle contractions.
The remaining steps, namely the transformation into the canonical decomposition and the construction of the hypercactus, follow the original framework.

\subsection{Overall Algorithm.}
\label{subsec:overall}
Our algorithm builds on the framework of Chekuri and Xu~\cite{chekurihypergraphmincut} for computing a hypercactus representation of a hypergraph. It first computes a \emph{prime decomposition} of the input, then transforms it into the unique \emph{canonical decomposition}, and finally derives a hypercactus from this canonical form. Chekuri and Xu show that this can be done in $O(np + n^2 \log n)$ time for weighted hypergraphs and in $O(np)$ time for the unweighted case~\cite{chekurihypergraphmincut}.

At a high level, our algorithm consists of four stages; see \cref{alg:hypercactus}. First, we compute the exact minimum cut value $\lambda(H)$ using \textsc{HeiCut}, since this value is required throughout the decomposition process. 
Second, we apply an exact preprocessing phase that reduces the hypergraph to a smaller instance while preserving all minimum cuts. This data reduction process is described in Section~\ref{subsec:safe_kernelization}. Third, we compute a prime decomposition of the reduced instance using an optimized implementation of the Chekuri--Xu framework. This step is driven by a so-called split oracle, defined and discussed in Section~\ref{subsec:split-oracle}. Finally, we uncontract the resulting decomposition, transform it into the canonical decomposition, and construct the hypercactus. To obtain the canonical decomposition from a prime decomposition, we repeatedly merge pairs of decomposition elements that share a marker vertex whenever the merged element is still standard, that is, prime or a solid polygon. This routine takes $O(np)$ time~\cite{chekurihypergraphmincut}. The hypercactus is then also obtained in $O(np)$ time using Cheng's approach~\cite{Cheng1999} by replacing each element of the canonical decomposition by its corresponding hypercactus component and reconnecting these components through the shared marker vertices.

\begin{algorithm}[t]
	\caption{\textsc{Hypercactus}}
	\label{alg:hypercactus}
	\small
	\begin{algorithmic}
		
		\REQUIRE Hypergraph $H=(V,E)$
		\ENSURE Hypercactus $H^*$, vertex mapping $\phi_{H^*}:V \rightarrow V^*$
		
		\STATE $\lambda(H) \gets \textsc{HeiCut}(H)$
		\COMMENT{exact min-cut value}
		\STATE $H_{\mathrm{red}} \gets H$
		\COMMENT{current reduced hypergraph}
		\STATE $\rho_H \gets \mathrm{id}_V$
		\COMMENT{reduction map to the input hypergraph}
		
		\WHILE{\emph{first round or reduced in previous round}}
		\FORALL{exact reduction rules $r$}
		\STATE $H_{\mathrm{red}},\rho_H \gets
		\textsc{ApplyReduction}(H_{\mathrm{red}},r,\lambda(H),\rho_H)$
		\ENDFOR
		\ENDWHILE
		
		\STATE $D_{\mathrm{red}} \gets
		\textsc{Prime}(H_{\mathrm{red}},\lambda(H))$
		\COMMENT{prime decomposition}
		
		\STATE $D_H \gets
		\textsc{Uncontract}(D_{\mathrm{red}},\rho_H)$
		\COMMENT{lift solution}
		
		\STATE $D_H^c \gets
		\textsc{Canonical}(D_H)$
		\COMMENT{canonical decomposition}
		
		\STATE $H^*,\phi_{H^*} \gets
		\textsc{BuildHypercactus}(D_H^c,\lambda(H))$
		
		\STATE \RETURN $H^*,\phi_{H^*}$
		
	\end{algorithmic}
\end{algorithm}

\subsection{Preprocessing via Exact Data Reductions.}
\label{subsec:safe_kernelization}

Before computing the prime decomposition, we apply an exact preprocessing phase that aggressively reduces the hypergraph size while preserving \emph{all} minimum cuts. This phase is based directly on the reduction framework of \textsc{HeiCut}~\cite{ChhabraHeiCut}. 
As in \textsc{HeiCut}, we perform repeated contraction rounds guided by seven exact reduction rules, applying the rules in a fixed order until a full round yields no further contraction. 
\textsc{HeiCut}'s reduction rules require an upper bound $\hat{\lambda}$ on the minimum cut value. Since we first compute the exact minimum cut value $\lambda(H)$ using \textsc{HeiCut}, we use $\hat{\lambda}=\lambda(H)$ throughout the reduction phase.
Whenever a rule is applicable, the corresponding contraction is performed immediately, and we maintain the mapping from each vertex of the reduced instance to the original vertices merged into it.

The crucial difference from \textsc{HeiCut}\ is that, in the present setting, preprocessing must preserve every minimum cut and not only the minimum cut value $\lambda(H)$. We therefore use stricter versions of the \textsc{HeiCut}\ reduction rules within our algorithm, chosen so that each contraction preserves the full family of minimum cuts. These rules are summarized below: the strengthened conditions are highlighted in \textcolor{blue}{blue}, and for each rule we state the \emph{preservation} condition required to preserve the full family of minimum cuts. 

\begin{pruningrule}[\textbf{Singleton}]~\label{pr:trivial_edges}
	Remove any hyperedge~$e \in E$ where~$|e| = 1$ or $\omega(e) = 0$.\\
\end{pruningrule}

\begin{pruningrule}[\textbf{HeavyEdge}]~\label{pr:heavy_edges}
	Contract hyperedges~$e \in E$ where~$|e| \geq 2$ and $\omega(e) \textcolor{blue}{\textbf{>}} \hat{\lambda}$.
\end{pruningrule}
\textbf{{Preservation Condition}}:
\textit{A hyperedge of weight exactly $\lambda(H)$ may cross a minimum cut and therefore cannot be contracted when all minimum cuts must be preserved. Since we compute $\lambda(H)$ exactly before preprocessing, we use the strict condition $\omega(e)>\hat{\lambda}=\lambda(H)$. Any hyperedge satisfying this condition has weight larger than the total value of a minimum cut and hence cannot cross one. Contracting it therefore preserves the full family of minimum cuts.}

\begin{pruningrule}[\textbf{HeavyOverlap}]~\label{pr:heavy_overlap}
	For any overlap of~$s \geq 2$ hyperedges~$\bigcap_{i=1}^{s} e_i$ where \hbox{$\left|\bigcap_{i=1}^{s} e_i \right| \geq 2$ and $\sum_{i=1}^{s} \omega(e_i) \textcolor{blue}{\textbf{>}} \hat{\lambda}$}, contract $\bigcap_{i=1}^{s} e_i$ into a single vertex.
\end{pruningrule}
\textbf{Preservation Condition}:
\textit{If the total weight of the overlapping hyperedges is exactly $\sum_{i=1}^{s} \omega(e_i) = \lambda(H)$, their incident vertices may still be separated by a minimum cut. We therefore require the overlap weight to be strictly larger than $\hat{\lambda}=\lambda(H)$. Under this condition, no minimum cut can separate vertices in the contracted intersection, so the contraction preserves \hbox{all minimum cuts.}}

\begin{definition}[Nested Substructure]
	Let $e \in E$ be a hyperedge.  
	A \emph{nested substructure} of $e$ is a set of~\hbox{$s \geq 1$} distinct hyperedges $S := \{e_1, \dots, e_s\} \subseteq E \setminus \{e\}$
	such that for all $e_i \in S$ it holds that $e_i \subseteq e$.  
	We call $S$ a \emph{strictly nested substructure} if the union $U := \bigcup_{e_i \in S} e_i$ is strictly contained in $e$, i.e., $U \subsetneq e$.
\end{definition}

\begin{definition}[Escaping Path]\label{def:escape}
	For a hyperedge~$e\in E$, an \emph{escaping path} of $e$ is a path $P$ between
	two vertices $u\in e$ and $v\notin e$ such that none of the hyperedges in $P$ fully contain $e$, i.e., every hyperedge $e'\in P$ satisfies $e\nsubseteq e'$.
\end{definition}

\begin{pruningrule}[\textbf{NestedSubstructure}]~\label{pr:strictly_nested_isolated_substructures}
	Contract the union $U := \bigcup_{e_i \in S}$ of any \emph{inclusion-wise maximal} strictly nested substructure $S$ of a hyperedge~$e \neq V \in E$ for which there exists no escaping path of $e$ that starts in $U$. \\
\end{pruningrule}

\begin{pruningrule}[\textbf{ImbalancedVertex}]~\label{pr:viecut_2}
	Contract any hyperedge $e_{uv} = \{u, v\} \in E$ where
	$(d_{\omega}(u) < 2 \omega(e_{uv})$ or
	$d_{\omega}(v) < 2 \omega(e_{uv}))$
	\textcolor{blue}{and $d_\omega(u) > \hat{\lambda}$ and $d_\omega(v) > \hat{\lambda}$}.
\end{pruningrule}
\textbf{Preservation Condition}: \textit{This rule is applied only to size-two hyperedges $e_{uv}=\{u, v\}$. Suppose, without loss of generality, that $d_\omega(u)<2\omega(e_{uv})$. For any cut separating $u$ and $v$, moving $u$ to the side containing $v$ strictly decreases the cut value, since more than half of the total weight incident to $u$ is contributed by $e_{uv}$. Hence, no such cut can be a minimum cut unless it is the trivial cut that isolates $u$: in this case, moving $u$ would leave one side empty and therefore does not yield a valid cut.
	When preserving all minimum cuts, this exceptional case must also be excluded. The trivial cut isolating $u$ has value $d_\omega(u)$ and may therefore be minimum if $d_\omega(u)\leq\hat{\lambda}$. We consequently require $d_\omega(u)>\hat{\lambda}$ and $d_\omega(v)>\hat{\lambda}$ before contracting $e_{uv}$, ensuring that neither endpoint can induce a trivial minimum cut.}

\begin{pruningrule}[\textbf{ImbalancedTriangle}]~\label{pr:viecut_3}
	Contract any hyperedge~$e_{uv} = \{u, v\} \in E$ where \hbox{$\exists w \in V: e_{uw} = \{u, w\} \in E$} and $e_{vw} = \{v, w\} \in E$ with $d_\omega{(u)} \textcolor{blue}{\textbf{<}} 2(\omega(e_{uv}) + \omega(e_{uw}))$ and $d_\omega{(v)} \textcolor{blue}{<} 2(\omega(e_{uv}) + \omega(e_{vw}))$ \textcolor{blue}{and $d_\omega(u) > \hat{\lambda}$ and $d_\omega(v) > \hat{\lambda}$}.  
\end{pruningrule}
\textbf{Preservation Condition}:
\textit{Two cases can invalidate the contraction when all minimum cuts must be preserved. First, equality in either imbalance condition may correspond to an alternative minimum cut, so we require both inequalities to be strict. Second, either endpoint may itself induce a trivial minimum cut, so we additionally require $d_\omega(u)>\hat{\lambda}$ and $d_\omega(v)>\hat{\lambda}$. Together, these conditions exclude both sources of minimum cuts that would otherwise be destroyed by contracting $e_{uv}$.}

\begin{pruningrule}[\textbf{HeavyNeighborhood}]~\label{pr:viecut_4}
	Contract any hyperedge~$e_{uv} = \{u, v\} \in E$ where~$\omega(e_{uv}) + \sum_{w \in U} \min\{\omega(e_{uw}), \omega(e_{vw})\} \textcolor{blue}{\textbf{>}} \hat{\lambda}$ with $U := \{ w \in V : e_{uw} = \{u, w\} \in E \wedge e_{vw} = \{v, w\} \in E\}$. 
\end{pruningrule}
\textbf{Preservation Condition}:
\textit{For any cut separating $u$ and $v$, the hyperedge $e_{uv}$ must cross the cut, and for every common neighbor $w\in U$, at least one of $e_{uw}$ and $e_{vw}$ must also cross it. Therefore, $\omega(e_{uv})+\sum_{w\in U}\min{\omega(e_{uw}),\omega(e_{vw})}$
	is a lower bound on the value of every cut separating $u$ and $v$. If this bound is equal to $\hat{\lambda}$, such a cut may still be a minimum cut. We therefore require it to be strictly larger than $\hat{\lambda}=\lambda(H)$, which excludes any minimum cut separating $u$ and $v$ and makes the contraction safe.}

For the reduction rules inherited unchanged from \textsc{HeiCut}, the original correctness arguments already imply preservation of all minimum cuts where applicable. For each strengthened rule above, we have stated the additional condition required to exclude contractions that could remove a minimum cut.

\begin{theorem}
	Our reduction rules with $\hat{\lambda}=\lambda(H)$ preserve all minimum cuts of the input hypergraph.
\end{theorem}

\begin{proof}
	Reduction Rules~\ref{pr:trivial_edges} and~\ref{pr:strictly_nested_isolated_substructures} already preserve all minimum cuts without modification. For Reduction Rules~\ref{pr:heavy_edges} and \ref{pr:heavy_overlap}, the strict inequality implies that every contracted structure has weight strictly larger than the value of any minimum cut. For Reduction Rule~\ref{pr:viecut_4}, the derived lower bound on every cut separating $u$ and $v$ is strictly larger than $\hat{\lambda}$. Consequently, no minimum cut is destroyed by these contractions.
	For Reduction Rules~\ref{pr:viecut_2} and~\ref{pr:viecut_3}, the strict inequality guarantees that a contraction is performed only when replacing the affected cut structure would lead to a strictly smaller cut; hence no minimum cut is removed and replaced by another minimum cut of the same value. 
\end{proof}

A consequence of the data reductions is that a non-trivial minimum cut of the input hypergraph may appear as a trivial minimum cut in the reduced hypergraph, since a contracted vertex may model several input vertices. Such a cut would not be detected during the subsequent prime decomposition step (see Section~\ref{subsec:split-oracle}), when the algorithm searches the reduced hypergraph for non-trivial minimum cuts. To recover these cases, we maintain the set $Q$ of vertices of the reduced hypergraph that represent more than one original vertex. Before decomposing an element (i.e., hypergraph) $Y=(V_Y,E_Y)$, we check whether any vertex in $Q \cap V_Y$ defines a cut of value equal to the minimum cut $\lambda(H)$. If so, that vertex is separated immediately, ensuring that non-trivial minimum cuts are not lost \hbox{during decomposition.}

\subsection{Optimized Prime Decomposition.}
\label{subsec:split-oracle}
The core component of the hypercactus algorithm is the computation of a \emph{prime decomposition} of the input hypergraph $H$. 
Recall that a prime decomposition consists only of \emph{prime} elements, that is, decomposition elements that admit no split, where a split is a non-trivial minimum cut. 
For example, any element with fewer than four vertices is prime, since every minimum cut in such an element is necessarily trivial. 
Starting from the input hypergraph~$\{H\}$ (or specifically, the reduced hypergraph $H_{\mathrm{red}}$ in our case), one computes a prime decomposition by repeatedly identifying a split in one current element and cutting along that split. 
Chekuri and Xu formulate this recursion through a \hbox{\emph{split oracle}.}

\begin{definition}[Split Oracle~\cite{chekurihypergraphmincut}]
	A split oracle is a function that, given an element $Y=(V_Y,E_Y)$ in the current decomposition, outputs either a split in $Y$ or two vertices $s,t \in V_Y$ such that there is no $s$--$t$ split of value $\lambda(H)$ in $Y$.
\end{definition}

The recursion is then defined as follows. 
If the oracle returns a split $S$, the current element $Y$ is replaced by its \emph{simple refinement} induced by $S$, and the recursion continues on the two resulting elements. 
Otherwise, the oracle returns a pair $s,t$ for which no $s$--$t$ split exists. In that case, the algorithm contracts $s$ and $t$ and recurses on the contracted element.

After the recursive call returns, the contraction is undone and the algorithm checks whether the cut $\{\{s,t\}, V_Y \setminus \{s,t\}\}$ itself has value $\lambda(H)$. 
If so, then $\{s,t\}$ is a split and must form its own decomposition element.
Thus, the split oracle does not need to solve the full problem in one step; it only has to either expose one split or identify a pair that can be handled by contraction. 

\subsubsection{Chekuri--Xu Split Oracle.} Chekuri and Xu obtain a near-linear-time split oracle by reducing the problem to a carefully chosen minimum $s$--$t$ cut computation. 
The starting point is the following observation. 
Suppose we are given an element $Y$ and a pair of vertices $s,t \in V_Y$. 
If the minimum $s$--$t$ cut value in $Y$ is larger than $\lambda(H)$, then $Y$ contains no $s$--$t$ split. 
Otherwise, $Y$ contains an $s$--$t$ split if and only if there exists a non-trivial minimum $s$--$t$ cut in $Y$ (Lemma 4.1~\cite{chekurihypergraphmincut}). 
Since $\{s\}$ and $\{t\}$ are the only trivial minimum $s$--$t$ cuts, the existence of a third minimum $s$--$t$ cut already certifies an $s$--$t$ split.

To test this condition, Chekuri and Xu work with the Lawler expansion $\vec{G}_Y$ of $Y$, where every minimum $s$--$t$ cut in $Y$ corresponds to a minimum $s$--$t$ cut in $\vec{G}_Y$. 
Hence, the problem reduces to choosing a suitable pair $s,t$ and checking whether a maximum $s$--$t$ flow in $\vec{G}_Y$ reveals a non-trivial minimum $s$--$t$ cut.
They choose this pair via a tight ordering of $Y$. 
Let $v_1,\dots,v_n$ be a tight ordering, and set $s=v_{n-1}$ and $t=v_n$. 
By the defining property of tight orderings, $\{t\}$ is a minimum $s$--$t$ cut in $Y$. 
Thus, the oracle only needs to determine whether there exists another minimum $s$--$t$ cut that \hbox{is non-trivial.}

Chekuri and Xu implement this test through explicit minimum cut enumeration. 
More precisely, they apply the enumeration algorithm of Provan and Shier~\cite{Provan1996} to the residual graph of the maximum $s$--$t$ flow in $\vec{G}_Y$, and enumerate up to three distinct minimum $s$--$t$ cuts. 
If one of them is non-trivial, the oracle returns it as a split. 
Otherwise, the oracle returns the pair $s,t$, certifying that no $s$--$t$ split exists in $Y$. 
When the recursion later contracts $s$ and $t$, a subtle case arises if the cut $\{s,t\}$ itself has value $\lambda(H)$. 
In that case, $\{s,t\}$ is a split, but not an $s$--$t$ split. 
Chekuri and Xu handle this by always contracting $s$ and $t$, recursing on the contracted element, and then undoing the contraction when backtracking the recursion in order to test whether $\{s,t\}$ should instead form its own decomposition element.

\subsubsection{Our Optimizations.} We optimize Chekuri and Xu's prime decomposition algorithm in two ways. 
First, we replace the backtracking step of Chekuri and Xu by a simple \emph{forward check}. 
When the oracle returns vertices $s$ and $t$ such that no $s$--$t$ split exists in $Y$, we immediately test whether the cut $\{s,t\}$ itself has value $\lambda(H)$. 
If so, then $\{s,t\}$ is a split, although not an $s$--$t$ split, and must be separated immediately; otherwise, contracting $s$ and $t$ is safe. 
This is so, as the oracle has already ruled out all minimum splits separating $s$ from $t$, so the only remaining problematic case is that $s$ and $t$ together form one side of a minimum cut. 
This check can be performed by computing the cut $(\{s,t\}, V_Y \setminus \{s,t\})$ from the hyperedges incident to $s$ or $t$.

Second, we do not implement a minimum cut enumeration routine. 
The oracle only needs to determine whether a non-trivial minimum $s$--$t$ cut \emph{exists}, not to enumerate the family of minimum $s$--$t$ cuts. 

We therefore replace the explicit minimum cut enumeration step of the Chekuri--Xu oracle with an existence test on the residual graph of the maximum $s$--$t$ flow in $\vec{G}_Y$. Our implementation uses strongly connected components and constant-time split certificates that either resolve the oracle query directly or constrain the remaining search when they fail.
We now describe this optimization \hbox{in detail.}

Instead of enumerating minimum $s$--$t$ cuts in $\vec{G}_Y$ directly, we use the corresponding \emph{closed vertex sets} in the residual graph $G_f$ of the maximum $s$--$t$ flow in $\vec{G}_Y$. 
A set $C$ of vertices in a directed graph is \emph{closed} if there is no directed edge $(u,v)$ with $u \in C$ and $v \notin C$.
By the Picard--Queyranne correspondence~\cite{Picard1980}, a minimum $s$--$t$ cut in $\vec{G}_Y$ is equivalent to a closed vertex set in $G_f$ containing $s$ but not $t$. 
Thus, we can reason about cuts in $Y$ through the \emph{original vertices} in such sets.

The following theorem gives the criterion underlying \hbox{our oracle.}

\begin{theorem}
	\label{theorem:closed-vertex-split}
	Let $Y=(V_Y,E_Y)$ be a decomposition element, let $s,t \in V_Y$, and let $G_f$ be the residual graph of a maximum $s$--$t$ flow in the Lawler expansion $\vec{G}_Y$. 
	Suppose that the minimum $s$--$t$ cut value in $Y$ equals $\lambda(H)$.
	Then $Y$ contains an $s$--$t$ split if and only if $G_f$ contains a closed vertex set $C$ such that
	$
	s \in C, t \notin C, 2 \le |o(C)| \le |V_Y|-2
	$, where $o(C)$ is the set of \emph{original vertices} in $C$.
\end{theorem}

\begin{proof}
	By Picard--Queyranne, a closed vertex set $C$ in $G_f$ with $s \in C$ and $t \notin C$ corresponds to a minimum $s$--$t$ cut in $\vec{G}_Y$~\cite{Picard1980}. 
	By the cut-preserving property of the Lawler expansion~\cite{lawler1973cutsets}, this induces a minimum $s$--$t$ cut $(o(C), V_Y \setminus o(C))$ in $Y$. 
	If $2 \le |o(C)| \le |V_Y|-2$, then both sides of this cut contain at least two original vertices, so it is non-trivial and hence an $s$--$t$ split.
	Conversely, suppose $Y$ contains an $s$--$t$ split $S$. 
	Then $S$ is a non-trivial minimum $s$--$t$ cut in $Y$, so by the cut-preserving property of the Lawler expansion it corresponds to a minimum $s$--$t$ cut in $\vec{G}_Y$, and therefore to a closed vertex set $C$ in $G_f$ with $s \in C$ and $t \notin C$. 
	Since $S$ is non-trivial, both sides contain at least two original vertices, implying $2 \le |o(C)| \le |V_Y|-2$.
\end{proof}

Based on Theorem~\ref{theorem:closed-vertex-split}, we observe that, instead of enumerating minimum $s$--$t$ cuts in the Lawler expansion $\vec{G}_Y$, we can enumerate the closed vertex sets in the residual graph $G_f$ to determine the existence of an $s$--$t$ split in $Y$. 
To search for such sets, we may apply the algorithm of Schrage and Baker~\cite{schragebaker1978}. 
For this, however, the residual graph must be acyclic.

A standard way to obtain an acyclic graph is to contract the strongly connected components (SCCs) of $G_f$. 
This does not destroy any relevant closed vertex set: Picard and Queyranne show that an SCC cannot partially overlap with a closed vertex set, that is, either all vertices of the SCC belong to the set or none of them do~\cite{Picard1980}.
Thus, closed vertex sets of $G_f$ correspond naturally to closed vertex sets in the contracted SCC graph. 
We compute the SCCs of $G_f$ in linear time using a path-based depth-first search algorithm. 

With this, it is possible to implement the split oracle by applying the enumeration algorithm of Schrage and Baker~\cite{schragebaker1978} to the contracted SCC graph.
However, the full enumeration algorithm is unnecessary in our setting, since we only need to determine whether \emph{some} non-trivial minimum $s$--$t$ cut \emph{exists}.
We therefore process the contracted SCCs in reversed topological order, inspired by Sanders and Schulz~\cite{sandersschulzpart2011}.
In such an ordering, every cut position defines a closed vertex set in the contracted residual graph, because all crossing edges point in the same direction.
On this SCC ordering, we apply a sequence of constant-time \emph{split certificates}.
The certificates serve two purposes: they can resolve the split-oracle query directly, and when they do not, their failure restricts the structure of the remaining SCC ordering.
As we show below, these restrictions reduce the remaining case to a single dynamic-programming iteration of Schrage--Baker.

Since we are only interested in closed vertex sets that separate $s$ from $t$, we first show that the SCC containing $t$ can always be moved to the last position of the reversed topological ordering. 
We then show that every SCC of the contracted residual graph contains at least one original vertex of $Y$. 
Together, these form the basis of the split certificates that follow. 

\begin{theorem}
	\label{theorem:move_t_to_end}
	Let $s$ and $t$ be the last two vertices of a tight ordering of a hypergraph $Y$ with positive hyperedge weights. Let $G_f$ be the residual graph of a maximum $s$--$t$ flow in the Lawler expansion $\vec{G}_Y$, and let its SCCs be ordered in reversed topological order. 
	Then the SCC containing $t$ can be moved to the last position without destroying the reversed topological ordering.
\end{theorem}

\begin{proof}
	By construction, $s$ and $t$ are the last two vertices of a tight ordering of $Y$. 
	Hence $\{t\}$ is a minimum $s$--$t$ cut in $Y$. 
	In the corresponding maximum $s$--$t$ flow of $\vec{G}_Y$, every capacity-carrying arc $(e^-,e^+)$ associated with a hyperedge incident to $t$ is saturated. 
	Therefore, in the residual graph $G_f$, the SCC containing $t$ has no incoming edge from any other SCC. 
	Thus, moving it to the end of a reversed topological ordering preserves that ordering.
\end{proof}

\begin{theorem}
	\label{theorem:scc_contains_ov}
	Let $Y$ be a hypergraph with positive hyperedge weights. Every SCC of the residual graph $G_f$ of a finite-capacity maximum $s$--$t$ flow in the Lawler expansion $\vec{G}_Y$ contains at least one original vertex \hbox{of $Y$.}
\end{theorem}

\begin{proof}
	Assume for contradiction that some SCC $C$ of $G_f$ contains no original vertex. 
	Then every vertex of $C$ must be an auxiliary vertex of the form $e^-$ or $e^+$. 
	Consider first a vertex $e^- \in C$. 
	If some original vertex $v \in e$ sends positive flow to $e^-$, then both $(v,e^-)$ and a residual return path from $e^-$ back to $v$ exist, which places $v$ in the same SCC. 
	Otherwise, since $\omega(e)>0$, the residual edge $(e^-,e^+)$ is present.
	Together with the infinite-capacity edges $(e^+,v)$ and $(v,e^-)$ for any $v\in e$, this forms a directed cycle, placing $v$ in the same SCC as $e^-$.
	The argument for a vertex $e^+$ is symmetric. 
	Thus every SCC must contain at least one original vertex.
\end{proof}

\subsubsection{Split Certificates and Simplified Fallback.}
Theorems~\ref{theorem:move_t_to_end} and~\ref{theorem:scc_contains_ov} allow us to reason about candidate closed sets directly on the SCC DAG.
After moving the SCC of $t$ to the end of the reversed topological order, we apply the following constant-time checks in the order presented below.
If any one succeeds, the split oracle can terminate immediately.
Importantly, when none of the certificates succeeds, their combined failure conditions strongly restrict the SCC ordering. As shown below, these restrictions reduce the remaining search to a simplified fallback requiring only a single dynamic-programming iteration.

\begin{splitcertificate} \label{qc:scc-of-s}
	If the SCC containing $s$ contains at least two original vertices and does not appear immediately before the SCC containing $t$ in the reversed topological ordering, then cutting after the SCC of $s$ yields an $s$--$t$ split.
\end{splitcertificate}

\begin{proof}
	For any SCC $X$ in the reversed topological ordering, let $P(X)$ denote the union of all SCCs up to and including $X$. 
	Since the ordering is reversed topological, $P(X)$ is closed for every $X$. 
	Now let $X_s$ and $X_t$ denote the SCCs containing $s$ and $t$, respectively, and consider $C := P(X_s)$. 
	Then $C$ is closed, contains $s$, and excludes $t$, because $X_t$ appears later in the ordering. 
	By assumption, $X_s$ contains at least two original vertices, so $|o(C)| \ge 2$. 
	Since $X_s$ does not appear immediately before $X_t$, at least one additional SCC remains on the $t$-side, and by Theorem~\ref{theorem:scc_contains_ov}, that SCC contains an original vertex. 
	Hence $|V_Y \setminus o(C)| \ge 2$. 
	By Theorem~\ref{theorem:closed-vertex-split}, this yields a non-trivial minimum $s$--$t$ cut, that is, \hbox{an $s$--$t$ split.}
\end{proof}

\begin{splitcertificate} \label{qc:scc-before-s}
	If the SCC containing $s$ is not the first SCC in the reversed topological ordering and does not appear immediately before the SCC containing $t$, then cutting after the SCC containing $s$ yields \hbox{an $s$--$t$ split.}
\end{splitcertificate}

\begin{proof}
	Let $X_s$ and $X_t$ denote the SCCs containing $s$ and $t$, respectively, and set $C := P(X_s)$. 
	Then $C$ is closed, contains $s$, and excludes $t$. 
	Since $X_s$ is not the first SCC, $C$ contains at least one SCC before $X_s$; by Theorem~\ref{theorem:scc_contains_ov}, this contributes an original vertex outside $X_s$, and therefore $|o(C)| \ge 2$. 
	Since $X_s$ does not appear immediately before $X_t$, at least one additional SCC remains on the $t$-side, which again contains an original vertex by Theorem~\ref{theorem:scc_contains_ov}. 
	Thus $|V_Y \setminus o(C)| \ge 2$. 
	By Theorem~\ref{theorem:closed-vertex-split}, the induced cut gives an $s$--$t$ split.
\end{proof}

\begin{splitcertificate} \label{qc:two-between}
	If there are at least two SCCs strictly between the SCC containing $s$ and the SCC containing $t$, then cutting after the SCC immediately following the SCC containing $s$ yields an $s$--$t$ split.
\end{splitcertificate}

\begin{proof}
	Let $X_s$ and $X_t$ denote the SCCs containing $s$ and $t$, respectively, and let $X'$ be the SCC immediately following $X_s$ in the reversed topological ordering. 
	Set $C := P(X')$. 
	Then $C$ is closed, contains $s$, and excludes $t$. 
	Moreover, $C$ contains both $X_s$ and $X'$, so by Theorem~\ref{theorem:scc_contains_ov}, we have $|o(C)| \ge 2$. 
	Since there are at least two SCCs strictly between $X_s$ and $X_t$, at least one SCC remains on the $t$-side after cutting at $X'$, and together with $X_t$ this implies $|V_Y \setminus o(C)| \ge 2$. 
	By Theorem~\ref{theorem:closed-vertex-split}, the induced cut is an $s$--$t$ split.
\end{proof}

\begin{splitcertificate} \label{qc:fewer-than-four}
	If none of Split Certificates~1--3 applies and the contracted residual graph contains fewer than four SCCs, then no $s$--$t$ split exists.
\end{splitcertificate}

\begin{proof}
	Let $X_s$ and $X_t$ denote the SCCs containing $s$ and $t$, respectively, in the reversed topological ordering. 
	Since $\{t\}$ is a minimum $s$--$t$ cut in $Y$, the SCC $X_t$ can contain only one original vertex, namely $t$. 
	Otherwise, if $X_t$ contained some original vertex $u \neq t$, then no closed vertex set could separate $t$ from $u$, because an SCC cannot partially overlap with a closed vertex set. 
	This would contradict the existence of the minimum $s$--$t$ cut $\{t\}$.
	
	There are only three possible cases when the contracted residual graph has fewer than four SCCs.
	
	\emph{Case 1:} The ordering consists of exactly two SCCs, namely $X_s$ followed by $X_t$. 
	Then the only possible prefix separating $s$ from $t$ is $P(X_s)$, whose complement contains only $t$. 
	Hence the induced minimum $s$--$t$ cut is trivial.
	
	\emph{Case 2:} The ordering consists of three SCCs, with one SCC strictly between $X_s$ and $X_t$. 
	Since Split Certificate~\ref{qc:scc-of-s} did not apply, the SCC $X_s$ contains only one original vertex, namely $s$. 
	Moreover, $X_t$ contains only the original vertex $t$. 
	Thus, both possible separating prefixes yield trivial cuts: cutting after $X_s$ isolates $s$, while cutting after the middle SCC isolates $t$.
	
	\emph{Case 3:} The ordering consists of three SCCs, with one SCC before $X_s$. 
	To separate $s$ from $t$, the only possible prefix is $P(X_s)$. 
	Its complement is exactly $X_t$, which contains only the original vertex $t$. 
	Hence the induced minimum $s$--$t$ cut is again trivial.
	
	In all cases, every minimum $s$--$t$ cut is trivial. Therefore, no $s$--$t$ split exists.
\end{proof}

If none of the split certificates succeeds, their combined failure conditions restrict the SCC ordering to a specific remaining case.
In particular, the failure of the preceding split certificates implies that the SCC containing $s$ must appear immediately before the SCC containing $t$, while the failure of Split Certificate~\ref{qc:fewer-than-four} implies that the ordering contains at least four SCCs.
Consequently, rather than applying the general Schrage--Baker enumeration algorithm, we require only a single iteration of the Schrage--Baker dynamic-programming algorithm to determine whether there exists a closed vertex set $C$ containing $s$ but excluding $t$, with $2 \leq |o(C)| \leq |V_Y|-2$.

\section{Experimental Evaluation.}

\begin{table*}[ht]
	\centering
	\caption{Average number of hyperedges and vertices for the input hypergraph, the reduced hypergraph, and the final hypercactus representation over all successful instances.}
	\label{tab:avg_sizes}
	\begin{tabular}{lrrrr}
		\toprule
		& \multicolumn{2}{c}{Weighted} & \multicolumn{2}{c}{Unweighted} \\
		\cmidrule(lr){2-3} \cmidrule(lr){4-5}
		Hypergraph & Num. Hyperedges & Num. Vertices & Num. Hyperedges & Num. Vertices \\
		\midrule
		Input       & 871,796.2 & 642,154.9 & 871,796.2 & 642,154.9 \\
		Reduced     & 55.9      & 6,216.4   & 24,948.3  & 29,993.3  \\
		Hypercactus & 17.4      & 6,177.2   & 1,772.7   & 8,390.9   \\
		\bottomrule
	\end{tabular}
\end{table*}

\begin{table*}[t]
	\centering
	\caption{Average per-instance percentage of the input hypergraph retained after preprocessing and in
		the final hypercactus. Percentages are computed for each instance first and then averaged.}
	\label{tab:avg_relative_sizes}
	\begin{tabular}{lrrrr}
		\toprule
		& \multicolumn{2}{c}{Weighted} & \multicolumn{2}{c}{Unweighted} \\
		\cmidrule(lr){2-3}\cmidrule(lr){4-5}
		Hypergraph & Hyperedges & Vertices & Hyperedges & Vertices \\
		\midrule
		Reduced     & \SI{0.217}{\percent} & \SI{1.364}{\percent}
		& \SI{16.121}{\percent} & \SI{14.263}{\percent} \\
		Hypercactus & \SI{0.015}{\percent} & \SI{1.160}{\percent}
		& \SI{6.450}{\percent} & \SI{3.444}{\percent} \\
		\bottomrule
	\end{tabular}
\end{table*}

We evaluate our algorithm on real-world instances by exploring three questions:

\begin{itemize}
	\item \textbf{RQ1}: How effective is the data reduction preprocessing in shrinking hypergraphs?
	\item \textbf{RQ2}: How well does our algorithm scale with the size of the input hypergraph?
	\item \textbf{RQ3}: How does our algorithm perform compared to the Chekuri and Xu baseline?
\end{itemize}

\subparagraph*{Baseline, Setup and Reproducibility.} We compare our algorithm against the algorithm of Chekuri and Xu~\cite{chekurihypergraphmincut}. Since no practical implementation of their algorithm is available, we implemented it based on the algorithmic description in the original work. The baseline, henceforth \textsc{Chekuri--Xu}, follows their prime decomposition procedure: for each decomposition element, it computes a tight ordering, selects its last two vertices $s$ and $t$, computes a maximum $s$--$t$ flow in the Lawler expansion, and applies the Provan--Shier minimum cut enumeration algorithm to determine whether an $s$--$t$ split exists. It then performs their recursive contraction procedure, before transforming the resulting prime decomposition into the canonical decomposition and constructing the hypercactus. In particular, this baseline does not use our preprocessing reductions, forward check optimization, split certificates, or simplified fallback.
Our algorithm is sequential, and each experiment was run on a single core of a machine with an \texttt{AMD EPYC 7702P} CPU and 996\,GB RAM. The CPU has 64 physical (128 logical) cores, with clock speeds between 1.5 and 2\,GHz, a 64\,MiB L2 cache (0.5\,MiB per thread), and uses the~\texttt{x86\_64} architecture. The system runs \texttt{Ubuntu 20.04.1 LTS} with Linux kernel~\texttt{5.4.0-187-generic}. Our algorithm is released as open source. To evaluate our algorithm, we use diverse hypergraphs from multiple domains. 
Our dataset comprises 488 real-world hypergraphs of up to 13 million vertices, used in prior work~\cite{DBLP:journals/corr/abs-2303-17679}.\footnote{\label{fn:datasets}Source code: \url{https://github.com/KaHIP/HeiCut}; Dataset: \url{https://doi.org/10.5281/zenodo.17142170}.} The hypergraphs originate from four well-established sources spanning three application domains: the ISPD98 VLSI Circuit Benchmark Suite~\cite{circuitbenchmark}, the DAC 2012 Routability-Driven Placement Contest~\cite{dacset}, the SuiteSparse Matrix Collection~\cite{sparsecollection}, and the International SAT Competition 2014~\cite{satbenchmark}. All hypergraphs are initially unweighted; we create weighted versions by assigning each vertex and each hyperedge a random weight drawn uniformly from the range~$[1, 100]$. This allows us to evaluate the effect of heterogeneous weights on the same underlying hypergraph structures.
We evaluate the algorithms under fixed resource limits of 4 hours runtime and 300 GB memory. Experiments were run using GNU Parallel~\cite{DBLP:journals/usenix-login/Tange11}, with 32 concurrent instances. An algorithm fails on an instance if it exceeds the time or memory limit.

\subparagraph*{Effectiveness of Preprocessing.}
To answer \textbf{RQ1}, we evaluate how much the exact reduction rules from Section~\ref{subsec:safe_kernelization} shrink the input before the decomposition phase of our algorithm. 
These reductions often simplify the hypergraph to the point that the recursive prime decomposition procedure described in Section~\ref{subsec:split-oracle} is either unnecessary or returns immediately.
In 35.5\% of all weighted and unweighted instances, preprocessing removes all hyperedges.
In these cases, the minimum cut value is $\lambda=0$, and the hypercactus can be constructed directly from the reduced hypergraph without invoking prime decomposition.
Each vertex of the reduced hypergraph represents one connected component and carries the total weight of the original vertices contracted into it.
We exclude these instances from the subsequent runtime analyses and baseline comparisons to focus on instances with positive minimum cut values.
In 44.9\% of the weighted instances and, more modestly, 13.3\% of unweighted instances, preprocessing reduces the hypergraph to fewer than four vertices. As discussed in Section~\ref{subsec:split-oracle}, such an instance admits no non-trivial split and is therefore already prime. The recursive procedure then terminates immediately, and the corresponding prime element is converted directly into its hypercactus representation.

Outside these cases, preprocessing still substantially reduces the input, although its effectiveness differs between weighted and unweighted instances, as shown in Tables~\ref{tab:avg_sizes} and~\ref{tab:avg_relative_sizes}. Across all successful instances, weighted hypergraphs are reduced on average to 0.22\% of their original hyperedges and 1.36\% of their vertices, while unweighted hypergraphs retain 16.12\% and 14.26\%, respectively. Thus, preprocessing substantially condenses both variants before the prime decomposition is computed, but the reductions are stronger on weighted instances. In the unweighted case, some hypergraphs are not reduced at all; for example, \texttt{G2\_circuit.mtx} contains 150{,}102 vertices and 150{,}102 hyperedges, and preprocessing leaves the instance unchanged.

\begin{figure*}[ht!]
	\centering
	\begin{minipage}{0.48\linewidth}
		\centering
		\includegraphics[width=\linewidth]{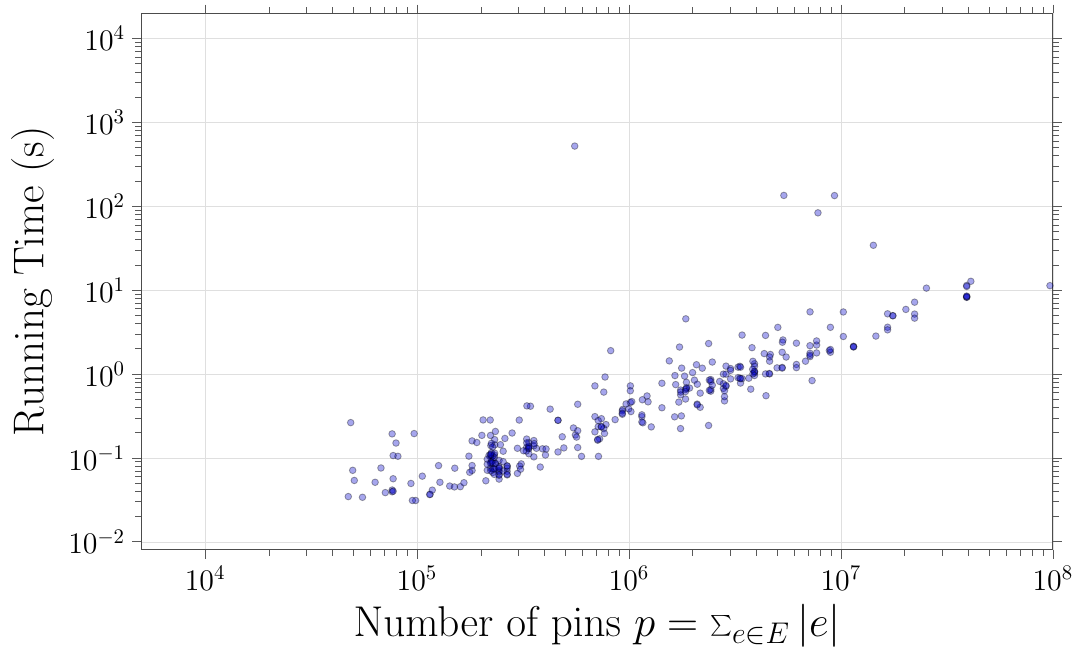}
		\hbox{(a) Weighted}
	\end{minipage}
	\hfill
	\begin{minipage}{0.48\linewidth}
		\centering
		\includegraphics[width=\linewidth]{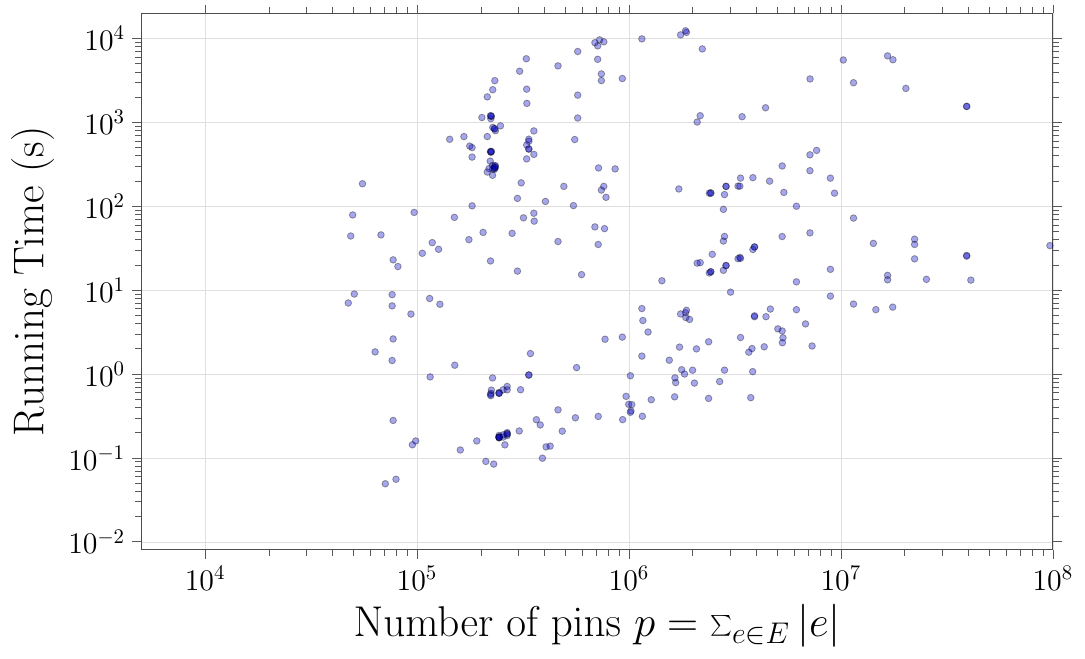}
		\hbox{(b) Unweighted}
	\end{minipage}
	\caption{Running time with increasing number of pins $p$ after excluding zero-mincut instances.}
	\label{fig:scale_with_p}
\end{figure*}

The difference in the effectiveness of reductions in the weighted and unweighted cases is consistent with the strict inequalities used by the reduction rules to preserve all minimum cuts. For example, a hyperedge can be contracted only when its weight is strictly larger than the current minimum cut value. Consequently, this rule cannot contract an edge of a connected unweighted hypergraph, since every edge has weight one and $\lambda\geq 1$. In the weighted variants, heterogeneous edge weights can create edges or overlaps whose total weight is larger than $\lambda$, making them safely contractible. The resulting contractions can then enable further reductions in subsequent rounds. Uniform weights also create more ties among minimum cuts, so structures whose local contribution is exactly $\lambda$ must be retained. This is consistent with the resulting hypercacti: on average across all successfully processed instances, the hypercacti of unweighted instances contain $1.36\times$ as many vertices and $101.9\times$ as many hyperedges as those of weighted instances (Table~\ref{tab:avg_sizes}), indicating substantially more global minimum cut structure in the unweighted case.

\begin{figure*}[ht!]
	\centering
	\begin{minipage}{0.48\linewidth}
		\centering
		\includegraphics[width=\linewidth]{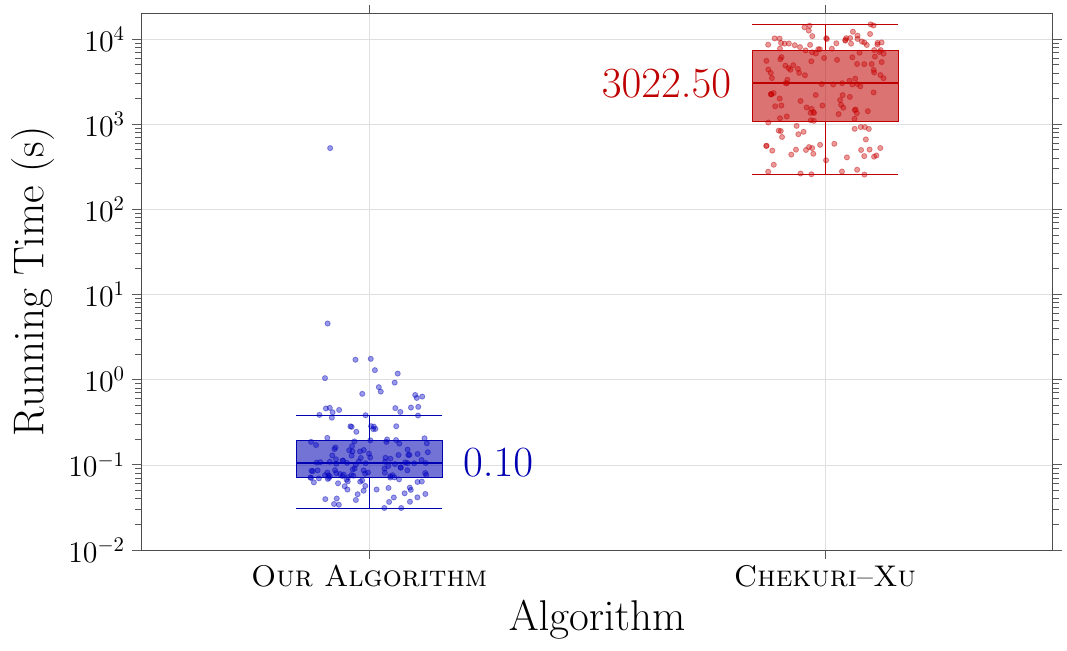}
		\hbox{(a) Weighted}
	\end{minipage}
	\hfill
	\begin{minipage}{0.48\linewidth}
		\centering
		\includegraphics[width=\linewidth]{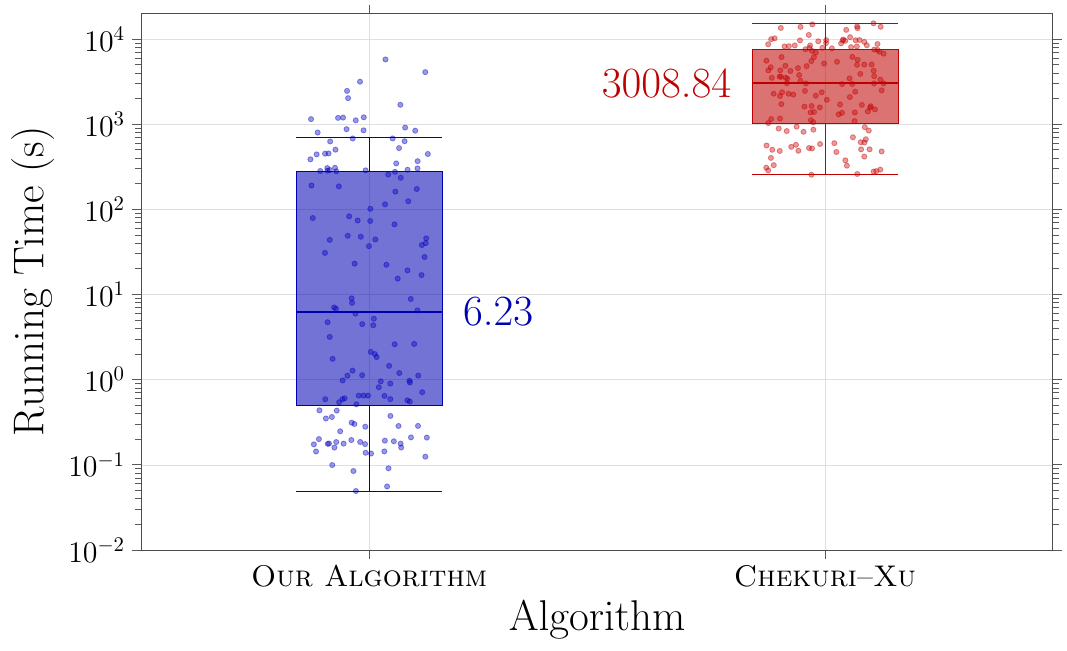}
		\hbox{(b) Unweighted}
	\end{minipage}
	\caption{Running time comparison boxplots (log scale) between the baseline \textsc{Chekuri--Xu} algorithm and our optimized algorithm after excluding zero-mincut and unsuccessful instances.}
	\label{fig:runtime_boxplots}
\end{figure*}

\subparagraph*{Scalability.}
To answer \textbf{RQ2}, we analyze the running time of our algorithm as a function of the number of pins $p$, which captures the total incidence structure of the hypergraph (see Figure~\ref{fig:scale_with_p}). We exclude those 35.5\% of instances with a minimum cut of value $\lambda = 0$, where the hypercactus is returned directly from the reduced hypergraph. Our algorithm computes all minimum cuts for all remaining weighted instances and for 89.8\% of the remaining unweighted instances within the given time limit. On weighted instances, the median runtime is $0.33$ seconds, with 95.0\% of instances finishing within $5.64$ seconds, and only 10 instances requiring more than $10$ seconds. Among the unweighted instances that are solved within the time limit, the algorithm is slower, with a median runtime of $25.98$ seconds and a 95th-percentile runtime of $5{,}477.56$ seconds. This is because the reductions are less effective, as described above.

Runtime does not grow uniformly with the number of pins as shown by the spread of instances in Figure~\ref{fig:scale_with_p}, indicating that input size alone does not determine performance. Rather, runtime also depends on the presence of structures that satisfy the conditions of our reduction rules, such as heavy hyperedges and heavy overlaps.
For example, while the slowest weighted instance has only 554{,}466 pins and takes 523.13 seconds, the largest weighted instance by pins, with about 96 million pins, finishes in 11.34 seconds.
This effect is more pronounced on unweighted instances (Figure~\ref{fig:scale_with_p}(b)).
Overall, our algorithm scales well in practice, with low to moderate running times shaped predominantly by the amount of reducible structure in the instance.

\subparagraph*{Baseline Comparison.} As a baseline, we implement the original algorithm of Chekuri and Xu without our practical optimizations. The runtime distributions are shown in Figure~\ref{fig:runtime_boxplots}(a) and
Figure~\ref{fig:runtime_boxplots}(b). 
We again exclude the instances with minimum cut value $\lambda=0$ for fair comparison. On the remaining instances, \textsc{Chekuri--Xu} computes all minimum cuts for 47.9\% of the weighted and 47.0\% of the unweighted instances within the given time limit and our algorithm does so for 100\% of weighted and 89.8\% of unweighted instances. Considering only instances completed by both algorithms, our algorithm has a median runtime of 0.10 seconds on weighted and 6.23 seconds on unweighted instances; \textsc{Chekuri--Xu} has a median runtime of 3022.50 seconds on weighted and 3008.84 seconds on unweighted instances. These results illustrate the role of our algorithmic optimizations in translating the theoretical framework of Chekuri and Xu into an implementation that scales to large real-world instances.

We additionally run our algorithm without the preprocessing reductions to isolate the impact of our optimized prime decomposition step. Excluding instances with minimum cut value $\lambda=0$, this variant solves 60.3\% of both weighted and unweighted instances within the time limit, with median runtimes of 981.05 and 1052.68 seconds, respectively, across the solved instances. The optimized prime decomposition alone therefore increases the completion rate over the \textsc{Chekuri--Xu} baseline by 12.4 percentage points on weighted instances and 13.3 percentage points on unweighted instances. Considering only instances completed by both algorithms, our algorithm without preprocessing has a median runtime of $774.78$ seconds and $781.60$ seconds on weighted and unweighted instances respectively, achieving approximately $4\times$ speedup over \textsc{Chekuri--Xu} in both cases. This ablation shows that the prime decomposition optimizations contribute independently to the practical scalability of the algorithm, while reductions provide the additional gains observed for the full method.

\section{Conclusion.}
We present the first practical, scalable algorithm for computing a compact representation of all minimum cuts of a hypergraph, building on and optimizing the theoretical hypercactus framework~\cite{chekurihypergraphmincut}. 
Specifically, we combine an exact data reduction phase that shrinks the input hypergraph while preserving all minimum cuts with several optimizations to the hypercactus construction procedure, including handling splits hidden by contraction, replacing backtracking with forward checking, and implementing the core recursion through an efficient residual-graph-based routine.
Our experimental evaluation on 488 real-world hypergraphs with up to 13 million vertices shows that the algorithm is effective in practice on both weighted and unweighted instances. 
On weighted inputs, the reduction phase decreases the average number of hyperedges by roughly four orders of magnitude before the final hypercactus is constructed, and all instances are solved within constrained resource limits. 
On unweighted inputs with positive minimum cut values, our algorithm solves 89.8\% of the instances within the given resource limits, compared to 47.0\% for the baseline.
Overall, this provides the first scalable route to hypercactus construction in practice.

\section*{Acknowledgments.}
This work was supported by the Deutsche Forschungsgemeinschaft (DFG, German Research Foundation) under grant SCHU 2567/5-1.

\bibliographystyle{siamplain}
\bibliography{hypercactus_bib}

\begin{thebibliography}{10}

\bibitem{circuitbenchmark}
{\sc C.~J. Alpert}, {\em The {ISPD98} circuit benchmark suite}, in Proceedings
  of the 1998 International Symposium on Physical Design, {ISPD} 1998,
  Monterey, CA, USA, April 6-8, 1998, M.~Sarrafzadeh, ed., {ACM}, 1998,
  pp.~80--85, \url{https://doi.org/10.1145/274535.274546}.

\bibitem{satbenchmark}
{\sc A.~Belov, D.~Diepold, M.~Heule, and M.~J\"arvisalo}, {\em {{T}he} {SAT}
  {{C}ompetition} 2014}.
\newblock \url{http://www.satcompetition.org/2014/index.shtml}, 2014.

\bibitem{doi:10.1126/science.aad9029}
{\sc A.~R. Benson, D.~F. Gleich, and J.~Leskovec}, {\em Higher-order
  organization of complex networks}, Science, 353 (2016), pp.~163--166,
  \url{https://doi.org/10.1126/science.aad9029}.

\bibitem{cai2005community}
{\sc D.~Cai, Z.~Shao, X.~He, X.~Yan, and J.~Han}, {\em Mining hidden community
  in heterogeneous social networks}, in Proceedings of the 3rd international
  workshop on Link discovery, LinkKDD 2005, Chicago, Illinois, USA, August
  21-25, 2005, J.~Adibi, M.~Grobelnik, D.~Mladenic, and P.~Pantel, eds., {ACM},
  2005, pp.~58--65, \url{https://doi.org/10.1145/1134271.1134280}.

\bibitem{chekurihypergraphmincut}
{\sc C.~Chekuri and C.~Xu}, {\em Computing minimum cuts in hypergraphs}, in
  Proceedings of the Twenty-Eighth Annual {ACM-SIAM} Symposium on Discrete
  Algorithms, {SODA} 2017, Barcelona, Spain, Hotel Porta Fira, January 16-19,
  P.~N. Klein, ed., {SIAM}, 2017, pp.~1085--1100,
  \url{https://doi.org/10.1137/1.9781611974782.70}.

\bibitem{Cheng1999}
{\sc E.~Cheng}, {\em Edge-augmentation of hypergraphs}, Math. Program., 84
  (1999), pp.~443--465, \url{https://doi.org/10.1007/S101070050032}.

\bibitem{ChhabraHeiCut}
{\sc A.~Chhabra, C.~Schulz, B.~U\c{c}ar, and L.~Wilwert}, {\em Exact minimum
  cuts in hypergraphs at scale}, in Proceedings of the 28th Symposium on
  Algorithm Engineering and Experiments, {ALENEX} 2026, Vancouver, BC, Canada,
  January 11-12, 2026, R.~Chowdhury, S.~J. Puglisi, B.~Ren, and N.~Veldt, eds.,
  {SIAM}, 2026, pp.~169--181, \url{https://doi.org/10.1137/1.9781611978957.13}.

\bibitem{cunningham1983decomposition}
{\sc W.~H. Cunningham}, {\em Decomposition of submodular functions},
  Combinatorica, 3 (1983), pp.~53--68.

\bibitem{sparsecollection}
{\sc T.~A. Davis and Y.~Hu}, {\em The university of florida sparse matrix
  collection}, {ACM} Trans. Math. Softw., 38 (2011), pp.~1:1--1:25,
  \url{https://doi.org/10.1145/2049662.2049663}.

\bibitem{dinitz1976structure}
{\sc E.~A. Dinitz, A.~V. Karzanov, and M.~V. Lomonosov}, {\em On the structure
  of a family of minimal weighted cuts in graphs}, in Studies in Discrete
  Mathematics, A.~A. Fridman, ed., Nauka, Moskva, 1976, pp.~290--306.

\bibitem{ford_fulkerson_1956}
{\sc L.~R. Ford and D.~R. Fulkerson}, {\em Maximal flow through a network},
  Canadian Journal of Mathematics, 8 (1956), pp.~399--404,
  \url{https://doi.org/10.4153/CJM-1956-045-5}.

\bibitem{Gabow1991}
{\sc H.~N. Gabow}, {\em Applications of a poset representation to edge
  connectivity and graph rigidity}, in 32nd Annual Symposium on Foundations of
  Computer Science, San Juan, Puerto Rico, October 1-4, 1991, {IEEE} Computer
  Society, 1991, pp.~812--821, \url{https://doi.org/10.1109/SFCS.1991.185453}.

\bibitem{gawrychowski2020mincut}
{\sc P.~Gawrychowski, S.~Mozes, and O.~Weimann}, {\em Minimum cut in {$O(m
  \log^2 n)$} time}, in 47th International Colloquium on Automata, Languages,
  and Programming (ICALP 2020), A.~Czumaj, A.~Dawar, and E.~Merelli, eds.,
  vol.~168 of Leibniz International Proceedings in Informatics (LIPIcs),
  Dagstuhl, Germany, 2020, Schloss Dagstuhl -- Leibniz-Zentrum f{\"u}r
  Informatik, pp.~57:1--57:15,
  \url{https://doi.org/10.4230/LIPIcs.ICALP.2020.57},
  \url{https://drops.dagstuhl.de/entities/document/10.4230/LIPIcs.ICALP.2020.57}.

\bibitem{Gomory1961}
{\sc R.~E. Gomory and T.~C. Hu}, {\em Multi-terminal network flows}, Journal of
  the Society for Industrial and Applied Mathematics, 9 (1961), pp.~551--570,
  \url{https://doi.org/10.1137/0109047}.

\bibitem{DBLP:journals/corr/abs-2303-17679}
{\sc L.~Gottesb{\"{u}}ren, T.~Heuer, N.~Maas, P.~Sanders, and S.~Schlag}, {\em
  Scalable high-quality hypergraph partitioning}, {ACM} Trans. Algorithms, 20
  (2024), pp.~9:1--9:54, \url{https://doi.org/10.1145/3626527}.

\bibitem{haomincut1992}
{\sc J.~Hao and J.~B. Orlin}, {\em A faster algorithm for finding the minimum
  cut in a graph}, in Proceedings of the Third Annual {ACM/SIGACT-SIAM}
  Symposium on Discrete Algorithms, 27-29 January 1992, Orlando, Florida,
  {USA}, G.~N. Frederickson, ed., {ACM/SIAM}, 1992, pp.~165--174,
  \url{http://dl.acm.org/citation.cfm?id=139404.139439}.

\bibitem{HARTUV2000175}
{\sc E.~Hartuv and R.~Shamir}, {\em A clustering algorithm based on graph
  connectivity}, Inf. Process. Lett., 76 (2000), pp.~175--181,
  \url{https://doi.org/10.1016/S0020-0190(00)00142-3}.

\bibitem{he_derand_2024}
{\sc Z.~He, S.-E. Huang, and T.~Saranurak}, {\em Cactus representation of
  minimum cuts: Derandomize and speed up}, in Proceedings of the 2024
  {ACM-SIAM} Symposium on Discrete Algorithms, {SODA} 2024, Alexandria, VA,
  USA, January 7-10, 2024, D.~P. Woodruff, ed., {SIAM}, 2024, pp.~1503--1541,
  \url{https://doi.org/10.1137/1.9781611977912.61}.

\bibitem{hecactus2024}
{\sc Z.~He, S.-E. Huang, and T.~Saranurak}, {\em Cactus representations in
  polylogarithmic max-flow via maximal isolating mincuts}, in Proceedings of
  the 2024 {ACM-SIAM} Symposium on Discrete Algorithms, {SODA} 2024,
  Alexandria, VA, USA, January 7-10, 2024, D.~P. Woodruff, ed., {SIAM}, 2024,
  pp.~1465--1502, \url{https://doi.org/10.1137/1.9781611977912.60}.

\bibitem{henzinger2024mincut}
{\sc M.~Henzinger, J.~Li, S.~Rao, and D.~Wang}, {\em Deterministic near-linear
  time minimum cut in weighted graphs}, in Proceedings of the 2024 {ACM-SIAM}
  Symposium on Discrete Algorithms ({SODA}), {SIAM}, 2024, pp.~3089--3139,
  \url{https://doi.org/10.1137/1.9781611977912.111}.

\bibitem{viecut}
{\sc M.~Henzinger, A.~Noe, and C.~Schulz}, {\em Shared-memory exact minimum
  cuts}, in 2019 {IEEE} International Parallel and Distributed Processing
  Symposium, {IPDPS} 2019, Rio de Janeiro, Brazil, May 20-24, 2019, {IEEE},
  2019, pp.~13--22, \url{https://doi.org/10.1109/IPDPS.2019.00013}.

\bibitem{DBLP:conf/esa/HenzingerN0S20}
{\sc M.~Henzinger, A.~Noe, C.~Schulz, and D.~Strash}, {\em Finding all global
  minimum cuts in practice}, in 28th Annual European Symposium on Algorithms,
  {ESA} 2020, Pisa, Italy (Virtual Conference), September 7-9, 2020,
  F.~Grandoni, G.~Herman, and P.~Sanders, eds., vol.~173 of LIPIcs, Schloss
  Dagstuhl - Leibniz-Zentrum f{\"{u}}r Informatik, 2020, pp.~59:1--59:20,
  \url{https://doi.org/10.4230/LIPICS.ESA.2020.59}.

\bibitem{henzingerflowedgecon2020}
{\sc M.~Henzinger, S.~Rao, and D.~Wang}, {\em Local flow partitioning for
  faster edge connectivity}, {SIAM} J. Comput., 49 (2020), pp.~1--36,
  \url{https://doi.org/10.1137/18M1180335}.

\bibitem{karger2000mincut}
{\sc D.~R. Karger}, {\em Minimum cuts in near-linear time}, J. {ACM}, 47
  (2000), pp.~46--76, \url{https://doi.org/10.1145/331605.331608}.

\bibitem{kargernetworkreliability}
{\sc D.~R. Karger}, {\em A randomized fully polynomial time approximation
  scheme for the all-terminal network reliability problem}, {SIAM} Rev., 43
  (2001), pp.~499--522, \url{https://doi.org/10.1137/S0036144501387141}.

\bibitem{kargermincut1996}
{\sc D.~R. Karger and C.~Stein}, {\em A new approach to the minimum cut
  problem}, J. {ACM}, 43 (1996), pp.~601--640,
  \url{https://doi.org/10.1145/234533.234534}.

\bibitem{Klimmek1996}
{\sc R.~Klimmek and F.~Wagner}, {\em A simple hypergraph min cut algorithm},
  Technical Report B 96-02, Bericht FU Berlin Fachbereich Mathematik und
  Informatik, 1996,
  \url{http://edocs.fu-berlin.de/docs/servlets/MCRFileNodeServlet/
  FUDOCS_derivate_000000000297/1996_02.pdf}.

\bibitem{KrishnamurthyVLSI}
{\sc B.~Krishnamurthy}, {\em An improved min-cut algorithm for partitioning
  {VLSI} networks}, IEEE Transactions on Computers, C-33 (1984), pp.~438--446,
  \url{https://doi.org/10.1109/TC.1984.1676460}.

\bibitem{lawler1973cutsets}
{\sc E.~L. Lawler}, {\em Cutsets and partitions of hypergraphs}, Networks, 3
  (1973), pp.~275--285, \url{https://doi.org/10.1002/NET.3230030306}.

\bibitem{makwongmincut2000}
{\sc W.-K. Mak and D.~F. Wong}, {\em A fast hypergraph min-cut algorithm for
  circuit partitioning}, Integr., 30 (2000), pp.~1--11,
  \url{https://doi.org/10.1016/S0167-9260(00)00008-0}.

\bibitem{nagamochiedgecon1992}
{\sc H.~Nagamochi and T.~Ibaraki}, {\em Computing edge-connectivity in
  multigraphs and capacitated graphs}, {SIAM} J. Discret. Math., 5 (1992),
  pp.~54--66, \url{https://doi.org/10.1137/0405004}.

\bibitem{Nagamochi1994CanonicalCR}
{\sc H.~Nagamochi and T.~Kameda}, {\em Canonical cactus representation for
  minimum cuts}, Japan Journal of Industrial and Applied Mathematics, 11
  (1994), pp.~343--361,
  \url{https://api.semanticscholar.org/CorpusID:120648602}.

\bibitem{Nagamochi2012}
{\sc H.~Nagamochi, Y.~Nakao, and T.~Ibaraki}, {\em A fast algorithm for cactus
  representations of minimum cuts}, Japan Journal of Industrial and Applied
  Mathematics, 17 (2000), pp.~245--264,
  \url{https://doi.org/10.1007/BF03167346}.

\bibitem{Naor1997}
{\sc D.~Naor, D.~Gusfield, and C.~U. Martel}, {\em A fast algorithm for
  optimally increasing the edge connectivity}, {SIAM} J. Comput., 26 (1997),
  pp.~1139--1165, \url{https://doi.org/10.1137/S0097539792234226}.

\bibitem{padbergtsp}
{\sc M.~Padberg and G.~Rinaldi}, {\em A branch-and-cut algorithm for the
  resolution of large-scale symmetric traveling salesman problems}, {SIAM}
  Rev., 33 (1991), pp.~60--100, \url{https://doi.org/10.1137/1033004}.

\bibitem{Picard1980}
{\sc J.-C. Picard and M.~Queyranne}, {\em On the structure of all minimum cuts
  in a network and applications}, Mathematical Programming Studies, 13 (1980),
  pp.~8--16, \url{https://doi.org/10.1007/BFb0120902}.

\bibitem{Provan1996}
{\sc J.~S. Provan and D.~R. Shier}, {\em A paradigm for listing (s, t)-cuts in
  graphs}, Algorithmica, 15 (1996), pp.~351--372,
  \url{https://doi.org/10.1007/BF01961544}.

\bibitem{Queyranne1998}
{\sc M.~Queyranne}, {\em Minimizing symmetric submodular functions}, Math.
  Program., 82 (1998), pp.~3--12, \url{https://doi.org/10.1007/BF01585863}.

\bibitem{Ramanathannetworkreliability}
{\sc A.~Ramanathan and C.~J. Colbourn}, {\em Counting almost minimum cutsets
  with reliability applications}, Math. Program., 39 (1987), pp.~253--261,
  \url{https://doi.org/10.1007/BF02592076}.

\bibitem{sandersschulzpart2011}
{\sc P.~Sanders and C.~Schulz}, {\em Engineering multilevel graph partitioning
  algorithms}, in Algorithms - {ESA} 2011 - 19th Annual European Symposium,
  Saarbr{\"{u}}cken, Germany, September 5-9, 2011. Proceedings, C.~Demetrescu
  and M.~M. Halld{\'{o}}rsson, eds., vol.~6942 of Lecture Notes in Computer
  Science, Springer, 2011, pp.~469--480,
  \url{https://doi.org/10.1007/978-3-642-23719-5\_40}.

\bibitem{schragebaker1978}
{\sc L.~Schrage and K.~R. Baker}, {\em Dynamic programming solution of
  sequencing problems with precedence constraints}, Oper. Res., 26 (1978),
  pp.~444--449, \url{https://doi.org/10.1287/OPRE.26.3.444}.

\bibitem{stoerwagner1997}
{\sc M.~Stoer and F.~Wagner}, {\em A simple min-cut algorithm}, J. {ACM}, 44
  (1997), pp.~585--591, \url{https://doi.org/10.1145/263867.263872}.

\bibitem{DBLP:journals/usenix-login/Tange11}
{\sc O.~Tange}, {\em {GNU} parallel: The command-line power tool}, login Usenix
  Mag., 36 (2011),
  \url{https://www.usenix.org/publications/login/february-2011-volume-36-number-1/gnu-parallel-command-line-power-tool}.

\bibitem{dacset}
{\sc N.~Viswanathan, C.~J. Alpert, C.~C.~N. Sze, Z.~Li, and Y.~Wei}, {\em The
  {DAC} 2012 routability-driven placement contest and benchmark suite}, in The
  49th Annual Design Automation Conference 2012, {DAC} '12, San Francisco, CA,
  USA, June 3-7, 2012, P.~Groeneveld, D.~Sciuto, and S.~Hassoun, eds., {ACM},
  2012, pp.~774--782, \url{https://doi.org/10.1145/2228360.2228500}.

\bibitem{wucutclustering1993}
{\sc Z.~Wu and R.~M. Leahy}, {\em An optimal graph theoretic approach to data
  clustering: Theory and its application to image segmentation}, {IEEE} Trans.
  Pattern Anal. Mach. Intell., 15 (1993), pp.~1101--1113,
  \url{https://doi.org/10.1109/34.244673}.

\end{thebibliography}
\end{document}